\documentclass[aps,10pt,twocolumn,prl,preprintnumbers,floatfix]{revtex4-2}
\usepackage{dcolumn}
\usepackage{mathtools}
\usepackage{amssymb}
\usepackage{bm}
\usepackage{pifont}
\usepackage{psfrag}
\usepackage{epstopdf}
\usepackage{wasysym}
\usepackage{amsmath}
\usepackage{tipa}
\usepackage{setspace}
\usepackage{booktabs}
\usepackage[usenames]{color}
\usepackage{physics}
\usepackage{microtype}
\usepackage{ulem}
\usepackage[hidelinks]{hyperref}

\graphicspath{{main_text-10-16-assets/}{./}}

\begin{document}

\title{Entanglement-assisted conditional non-Hermitian sensing with trapped ions}
\author{B. Wang$^{1,2}$}\thanks{Co-first authors with equal contribution}
\author{W.-F. Yuan$^{1,2}$}\thanks{Co-first authors with equal contribution}
\author{G.-Y. Ding$^{3,1}$}
\author{W.-Q. Ding$^{1,2}$}
\author{H.-J. Du$^{1,2}$}
\author{J.-C. Li$^{3,1}$}
\author{N. Li$^{1,2}$}
\author{F. Zhou$^{1,4}$}
\email{zhoufei@wipm.ac.cn}
\author{J.-Q. Zhang$^{1}$}
\email{zhangjianqi@apm.ac.cn}
\author{T.-P. Xiong$^{5}$}
\email{xiongtp@guet.edu.cn}
\author{M. Feng$^{1,4,6,7}$}
\email{mangfeng@wipm.ac.cn}
\affiliation{
$^{1}$ Innovation Academy of Precision Measurement Science and Technology, Chinese Academy of Sciences, Wuhan, 430071, China\\
$^{2}$ School of Physics, University of the Chinese Academy of Sciences, Beijing 100049, China\\
$^{3}$ Guangzhou Institute of Industrial Intelligence, Guangzhou, 511458, China\\
$^{4}$ Research Center for Quantum Precision Measurement, Guangzhou Institute of Industry Co. Ltd, Guangzhou, 511458, China\\
$^{5}$ Key Laboratory of Quantum Information Technology, Guilin University of Electronic Technology, 541004 Guilin, China\\
$^{6}$ Key Laboratory of Low-Dimensional Quantum Structures and Quantum Control of Ministry of Education, Department of Physics and Synergetic Innovation Center for Quantum Effects and Applications, Hunan Normal University, Changsha 410081, China\\
$^{7}$ Department of Physics, Zhejiang Normal University, Jinhua 321004, China}

\begin{abstract}
Quantum metrology explores the ultimate precision limits allowed by quantum mechanics, enabling next-generation sensing technologies. Quantum entanglement and non-Hermitian dynamics, particularly near exceptional points, have emerged as two powerful but distinct paradigms for advancing quantum metrology. However, whether entanglement can further enhance the dissipation-enabled sensitivity of non-Hermitian systems has remained experimentally unexplored due to its fragility under dissipation. Here, we experimentally demonstrate that entanglement can provide an additional advantage in the conditional quantum Fisher information of a non-Hermitian sensor. Using a trapped-ion platform, we implement non-Hermitian quantum sensing in a minimal entanglement system, i.e., a two-qubit system, enabling a direct comparison between separable and entangled initial states under identical local non-Hermitian evolutions. We show that entanglement enhances the quantum Fisher information relative to an optimized pure-product benchmark within specific interrogation-time windows. This enhancement, observed for both multiplicative and non-multiplicative Hamiltonian parameters, indicates that entanglement is compatible with non-Hermitian sensing and can further improve its conditional sensitivity. We further attribute this enhancement to nonlocal correlations that contribute an inter-qubit covariance term to the parameter-generator variance under non-Hermitian dynamics. The operational metrological gain per initial preparation additionally depends on the survival probability associated with postselection. Our work establishes a framework where quantum correlations and non-Hermitian dynamics can be jointly exploited for enhanced quantum sensing.

\end{abstract}
\maketitle

Quantum-enhanced sensing seeks to improve parameter-estimation precision by exploiting resources that are unavailable in classical measurement strategies. Two such resources are quantum correlations and engineered non-Hermitian dynamics. Entanglement can enhance the response of multipartite probes through collective correlations, while non-Hermitian evolution reshapes the state response through controlled dissipation and postselected dynamics~\cite{giovannetti_quantum-enhanced_2004,degen_quantum_2017,giovannetti_advances_2011}. A natural question is whether these two mechanisms can be combined so that entanglement provides an additional sensing advantage under non-Hermitian evolution.

In conventional quantum metrology, the role of entanglement is well established. For unitary parameter encoding, entangled probes can increase the variance of a collective generator and thereby enhance the quantum Fisher information (QFI) beyond that attainable with product probes~\cite{giovannetti2011advances,toth_quantum_2014}. For two probes undergoing identical local encoding, this comparison is naturally made against the optimal separable or product-state strategy under the same dynamics. Once the encoding becomes non-unitary and conditional, however, the situation changes qualitatively: dissipation modifies both the state and the probability that a sensing trial remains in the relevant subspace.

Non-Hermitian systems provide a controllable setting to explore this regime. In parity-time ($\mathcal{PT}$)-symmetric and related systems, controlled loss can strongly modify the spectrum and parameter response, particularly near exceptional points where eigenvalues and eigenstates coalesce~\cite{bender_real_1998,bender_complex_2002,el-ganainy_non-hermitian_2018,bender_making_2007,yu_quantum_2023,alipour_quantum_2014,ding_fundamental_2023,ying_universal_2024,hodaei_enhanced_2017,lai_observation_2019,chen_exceptional_2017,xiao_non_2024,zhou_non_2025}. These effects have motivated sensing experiments in photonic, metamaterial, non-reciprocal, atomic, trapped-ion, superconducting, and solid-state platforms~\cite{feng_single-mode_2014,hodaei_parity-timesymmetric_2014,miao_orbital_2016,kang_chiral_2016,kang_effective_2013,xiao_effective_2016,fleury_negative_2014,peng_paritytime-symmetric_2014,feng_nonreciprocal_2011,li_observation_2019,jiang_anti-parity-time_2019,ding_experimental_2021,wang_observation_2021,naghiloo_quantum_2019,xu_metrological_2022,bender_faster_2007,zheng_observation_2013,wu_observation_2019,liu_dynamically_2021}. Most quantum implementations, however, have involved single-particle or effectively single-qubit sensors, so the role of inter-particle quantum correlations under local non-Hermitian sensing dynamics remains much less explored.

The central difficulty is that non-Hermitian sensing is intrinsically conditional. Postselection retains only a parameter-dependent fraction of the initial preparations, so a large QFI of the normalized surviving state does not necessarily imply a larger amount of information per initial trial. A meaningful assessment must therefore distinguish the conditional sensitivity of retained events from the total metrological information when survival probability is included. At the same time, any correlation-enabled enhancement should be compared with the best product probe evolving under the same local non-Hermitian dynamics, rather than with a single experimentally convenient product state. These considerations make entanglement-assisted  non-Hermitian sensing both a resource-comparison problem and a postselection problem.

Here, we investigate this interplay experimentally using two trapped ions subjected to the same calibrated local non-Hermitian sensing sequence, with no inter-ion interaction applied during the sensing stage. Entanglement is introduced only through the initial probe state, allowing the contribution of the initial inter-qubit correlations to be separated from correlations generated by the sensing dynamics. We prepare a product superposition state and a high-fidelity Bell-state probe and compare their conditional sensing performance for both multiplicative and non-multiplicative Hamiltonian parameters. We further optimize the conditional QFI over all pure-product inputs and identify regimes in which the Bell-state probe exceeds this benchmark. The enhancement is traced to the inter-qubit covariance between local parameter generators, while the distinction between conditional sensitivity and information per initial preparation is maintained throughout the analysis.

For an unbiased estimator $\hat{\phi}$ of an unknown parameter $\phi$, the quantum Cramér-Rao bound (QCRB) gives $\text{Var}(\hat{\phi})\geq1/(nF_\phi)$~\cite{toth_quantum_2014,braunstein_statistical_1994,braunstein_generalized_1996,pang_quantum_2014,helstrom_quantum_1969}, where $n$ is the number of independent retained events and $F_\phi$ denotes the QFI. The QFI is the maximum Fisher information attainable over all possible measurements. For a normalized pure state, the QFI is given by $F_\phi=4[\bra{\partial_\phi\psi_\phi}\ket{\partial_\phi\psi_\phi}-|\bra{\psi_\phi}\ket{\partial_\phi\psi_\phi}|^2]$.

Considering our system to be governed by a non-Hermitian Hamiltonian, we adopt an approach based on the generator of the parameter of interest. The QFI for parameter $\phi$ is given by:
\begin{equation}
F_\phi=4\text{Var}(\hat{g_\phi})=4(\langle{\hat{g}^\dagger\hat{g}}\rangle_\phi-\langle\hat{g}^\dagger\rangle_\phi\langle\hat{g}\rangle_\phi),
\label{eq:F-phi} 
\end{equation}
where $\hat{g_\phi}\equiv i(\frac{\partial U_\phi}{\partial\phi})U^{-1}_\phi $ is the generator of the evolution operator $U_\phi = e^{-iH_\phi t}$~\cite{Yuan_SM}. This formulation yields the conditional QFI of the normalized postselected state for parameter-independent pure inputs, including entangled states, with expectations evaluated in the normalized conditional output. For the ideal Bell probe, the projective population measurement used here satisfies the optimality condition and attains the conditional QFI, whereas it is not generally optimal for the product probe~\cite{yurke_su2_1986,huelga_improvement_1997}. We therefore distinguish the theoretical conditional QFI from model-assisted QFI estimates inferred from the experimental populations; these are distinct from the readout-specific classical Fisher information. Detailed calculations can be found in~\cite{Yuan_SM}.

\begin{figure}[t!]
		\centering
		\includegraphics[width=1.0\linewidth]{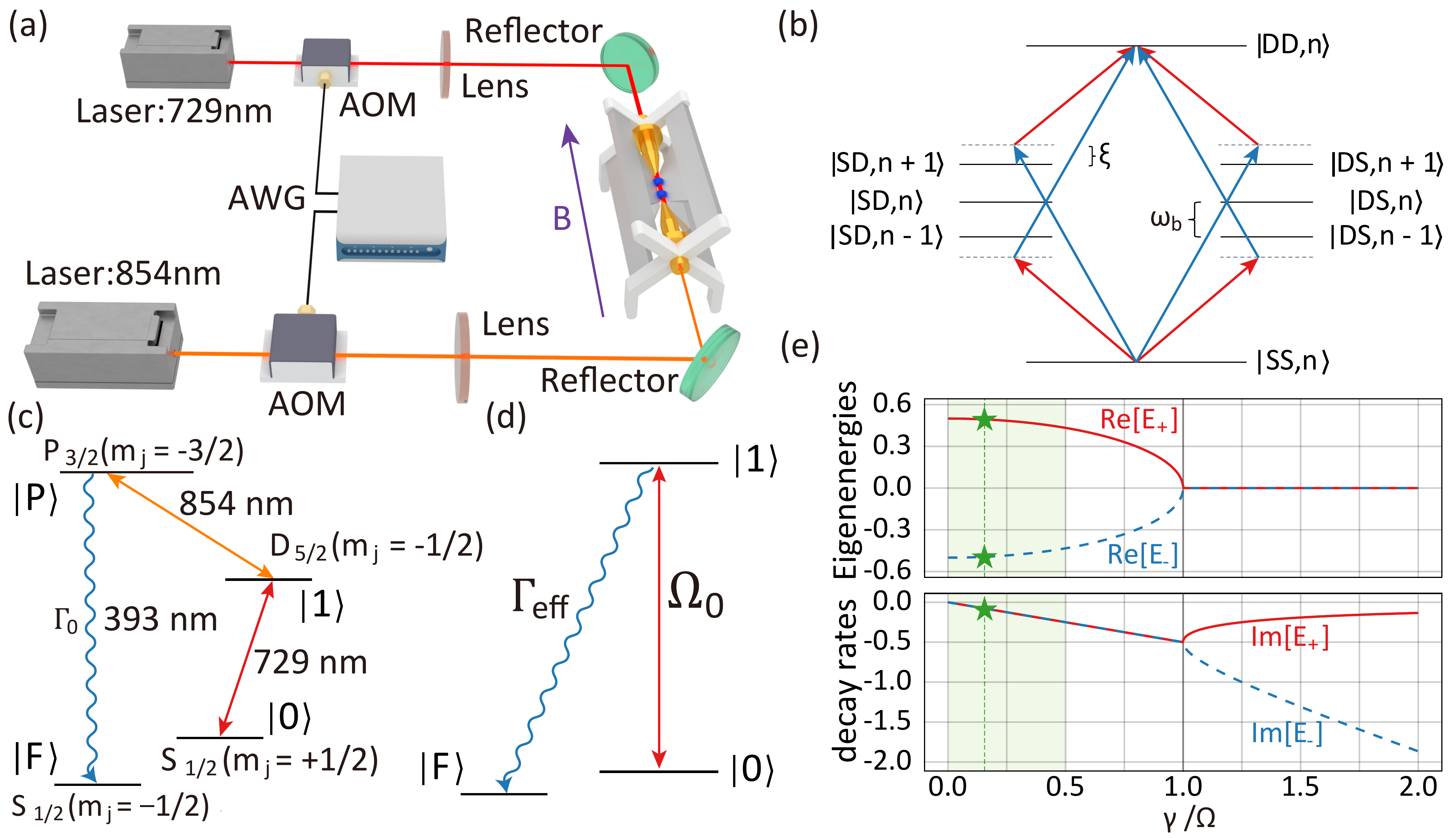}
		\caption{(\textbf{a}) Configuration of the trapped-ion experiment. A static magnetic field (purple arrow) provides the quantization axis. The 729 nm laser drives coherent transitions for quantum logic operations and state evolution, while the 854 nm laser engineers the controlled dissipation. An arbitrary waveform generator (AWG) and an acousto-optic modulator (AOM) enable precise control of the laser pulses. (\textbf{b}) Level scheme for generating the two-ion entangled state via a Mølmer–Sørensen gate. The gate utilizes the ions' shared motional mode ($\ket{n}$, the breathing mode) with a symmetric detuning $\xi$. (\textbf{c}) Relevant energy levels of $^{40}\text{Ca}^{+}$ ion. (\textbf{d}) The effective two-level system for implementing non-Hermitian dynamics. (\textbf{e}) Eigenvalues of the effective non-Hermitian Hamiltonian. The system is in the exact $\mathcal{PT}$-symmetric phase for $\gamma/\Omega<1$ and the broken phase for $\gamma/\Omega>1$, with an exceptional point at $\gamma/\Omega=1$. The dotted line marks the experimental working point ($\alpha=\pi/10$). The light green region depicts the range of $\gamma/\Omega$ accessible under the experimental condition of $\gamma=\Omega/2\sin\alpha$ for $0<\alpha<\pi/2$.}
		\label{fig:experiment_setup} 
\end{figure}

To experimentally investigate the interplay of entanglement and non-Hermitian dynamics, we construct a highly controllable quantum sensor based on two $^{40}\text{Ca}^{+}$ ions confined in a linear Paul trap (Fig.~\ref{fig:experiment_setup}(a)). The system provides a dual-qubit register and a well-isolated environment for engineering non-Hermitian dynamics. We applied a magnetic field of 4.12 Gauss at the trap center with the quantization axis aligned along the axial direction. Before starting the experiment, we performed Doppler cooling and electromagnetically induced transparency cooling followed by sideband cooling to prepare the ions in motional ground state. The average phonon number for the breathing mode is 0.06, indicating a nearly perfect ground-state cooling of the vibrational mode. The coherent transitions are driven by a 729~nm laser in resonance with the $\ket{4^2S_{1/2},m=1/2}\to\ket{3^2D_{5/2},m=-1/2}$ transition (Fig.~\ref{fig:experiment_setup}(c)). The entangled state is generated using the Mølmer–Sørensen (MS) gate with a corrected fidelity of 99.6(1)\%~\cite{Yuan_SM}. The parameters of MS gate are carefully chosen on the basis of the system characteristics and experimental conditions to ensure optimal fidelity in the entanglement generation process. We prepared a high-fidelity entangled state, providing a robust foundation for subsequent investigations of quantum dynamics. The detailed level scheme of two $^{40}\text{Ca}^{+}$ ions entangled via the MS gate is shown in Fig.~\ref{fig:experiment_setup}(b). The detailed description of our experimental setup, including the trap geometry, laser system, and control electronics, can be found in ~\cite{zhou_verifying_2016,zhang_energy-conversion_2024,yuan_beating_2026}.

\begin{figure}[t!]
		\centering
        \includegraphics[width=1.0\linewidth]{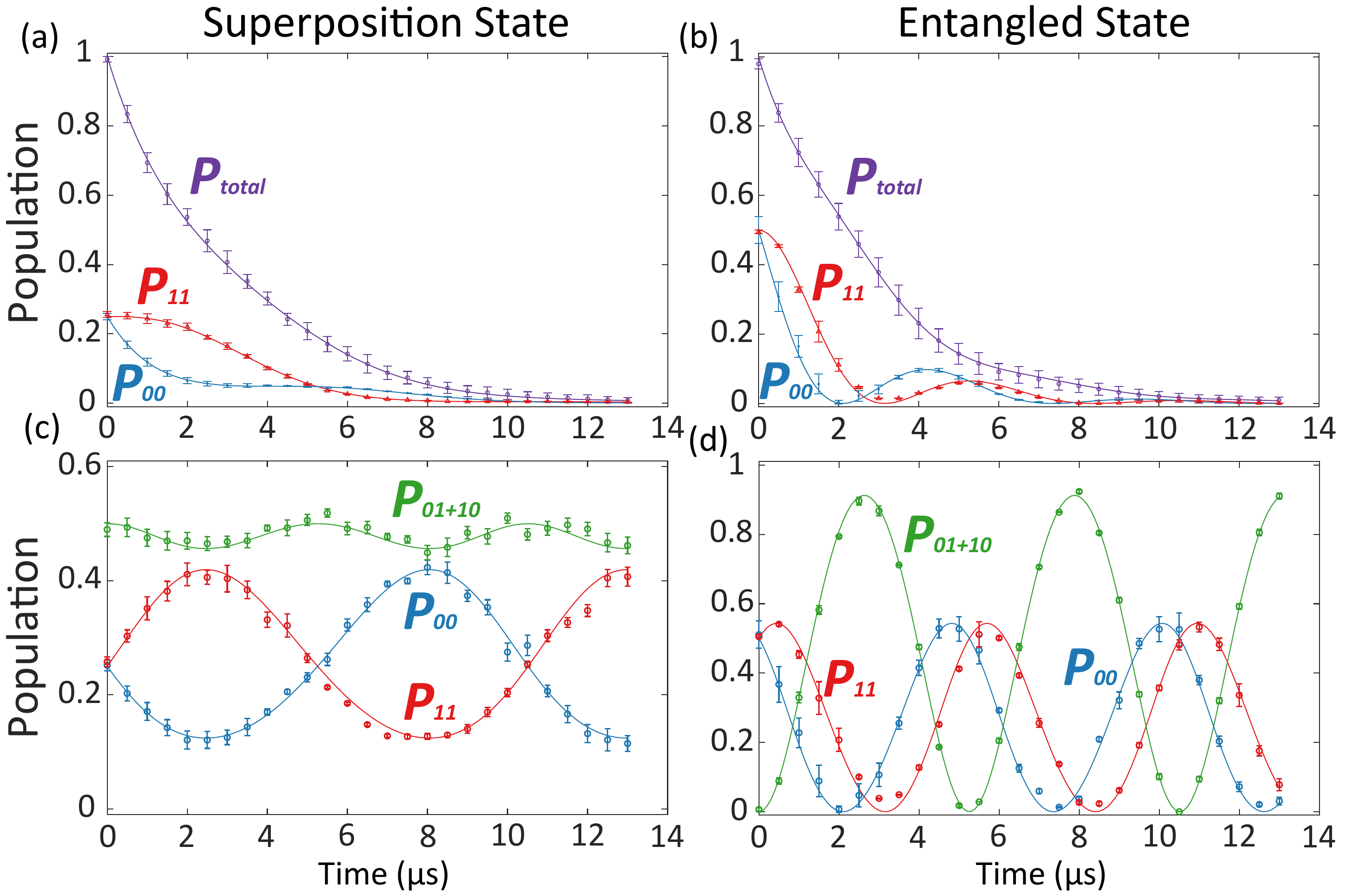} 
		\caption{Non-Hermitian population dynamics for superposition and entangled initial states. Solid lines are theoretical predictions, and data points are experimental results. (\textbf{a, b}) Unnormalized population dynamics for the superposition state (\textbf{a}) and the entangled state (\textbf{b}). The  total computational-subspace population $P_{\mathrm{total}}$ gives the survival probability, and $P_{01+10}$ denotes the combined populations $P_{01}+P_{10}$. (\textbf{c, d}) Normalized population dynamics for the superposition state (\textbf{c}) and the entangled state (\textbf{d}). After post-selection and normalization, the underlying coherent quantum dynamics, including oscillatory redistribution and interference, are revealed.}
		\label{fig:results} 
\end{figure}

To engineer the non-Hermiticity, we introduce a controlled dissipation channel by coupling the state $\ket{1}$ to the short-lived state $\ket{P}$ using a second, $\sigma^{-}$-polarized 854 nm laser. The state $\ket{P}$ rapidly decays to the state $\ket{F}$, which is outside the computational basis (Fig.~\ref{fig:experiment_setup}(d)). This configuration creates an effective two-level system with coherent coupling and a tunable decay rate $\Gamma_{\text{eff}}$, for the state $\ket{1}$, thereby realizing the desired non-unitary dynamics. The same 729~nm coherent drive and 854~nm dissipation scheme address both ions, and no inter-ion interaction is introduced during sensing. We therefore model the sensing dynamics using the same local Hamiltonian for both ions and compare its predictions with the measured population dynamics. The single-ion effective Hamiltonian is
\begin{equation}
\begin{aligned}
    H_{\text{eff}}&=s(\sigma_x-2i\sin{\alpha}\ket{1}\bra{1}),
\end{aligned}
\label{eq:H}
\end{equation}
where $s=\Omega/2$ is the multiplicative parameter (the coherent drive strength), and $\alpha$ is the non-multiplicative parameter that governs the dissipation rate through $\gamma=2s\sin{\alpha}=\Gamma_{\mathrm{eff}}/2$, where $\Gamma_{\mathrm{eff}}$ is the population decay rate of an undriven $\ket1$ state. This $\mathcal{PT}$-symmetric Hamiltonian possesses a phase boundary known as an exceptional point. The system undergoes a phase transition from the exact phase, characterized by real eigenvalues and stable dynamics, to the broken phase with complex eigenvalues, at the EP when the dissipation rate equals the coherent coupling strength (Fig.~\ref{fig:experiment_setup}(e)). Our experiments are conducted in the exact $\mathcal{PT}$-symmetric phase with $\alpha=\pi/10$, ensuring real energy eigenvalues and stable dynamics, yet close enough to the EP to benefit from enhanced sensitivity. We initialize the sensor in two distinct quantum states: a separable superposition state $\ket{\psi_s}=(\ket{00}+\ket{01}+\ket{10}+\ket{11})/2$ and a maximally entangled state $\ket{\psi_e}=(\ket{00}+\ket{11})/\sqrt{2}$, allowing a direct comparison of their metrological performance. The two-ion populations are measured by state-dependent fluorescence detection after the sensing evolution. Photon counts from spontaneous decay of the $^2P_{1/2}$ level distinguish the fluorescence signals associated with the two-ion internal states.

When the system evolves under a non-Hermitian Hamiltonian, the dissipation increases significantly, leading to a rapid decrease in the population. To balance the need to maintain a relatively high population while keeping the operating point close to the EP, we have chosen a working point within the $\mathcal{PT}$-symmetric phase. We implement the Hamiltonian $H_{\mathrm{eff}}$ with precisely controlled parameters ($s=2\pi\times50~\text{kHz}$ and $\alpha=\pi/10$). The working point is plotted as a star in Fig.~\ref{fig:experiment_setup}(e). The subsequent non-unitary evolution, governed by the operator $U(t)=u(t)\otimes u(t)$, with $u(t)=e^{-iH_{\mathrm{eff}}t}$, produces the time-dependent final state $\ket{\psi(t)}$. Through projective measurements and suitable basis rotations, we obtain $P_{00}$, $P_{11}$, and $P_{01+10}$. Each population measurement is repeated 10,000 times, and the measured populations follow the theoretical trends in Fig.~\ref{fig:results}. The raw measurement data, acquired through projective measurements on our two-qubit system, exhibit non-conserved population dynamics due to controlled loss. To extract physically meaningful information and facilitate direct comparison with theory, we carried out post-selection and renormalization of the measured populations. The normalized populations describe the state conditioned on remaining in the computational subspace; the retained fraction $P_{\mathrm{total}}$ is the survival probability. Detailed measurements and renormalization procedures can be found in~\cite{yuan_beating_2026}.

After applying post-selection and renormalization to the measured populations, the underlying coherent quantum dynamics becomes clearly visible (Fig.~\ref{fig:results}(c,d)). The normalized dynamics exhibit clear periodic oscillations of the state populations, reflecting the coherent evolution of multiple quantum states under the effective non-Hermitian Hamiltonian. Such oscillations arise naturally from the Schr\"odinger-like equation governing the dynamics, through the interplay between coherent coupling and controlled dissipation. 

\begin{figure}[t!]
\centering
\includegraphics[width=\linewidth]{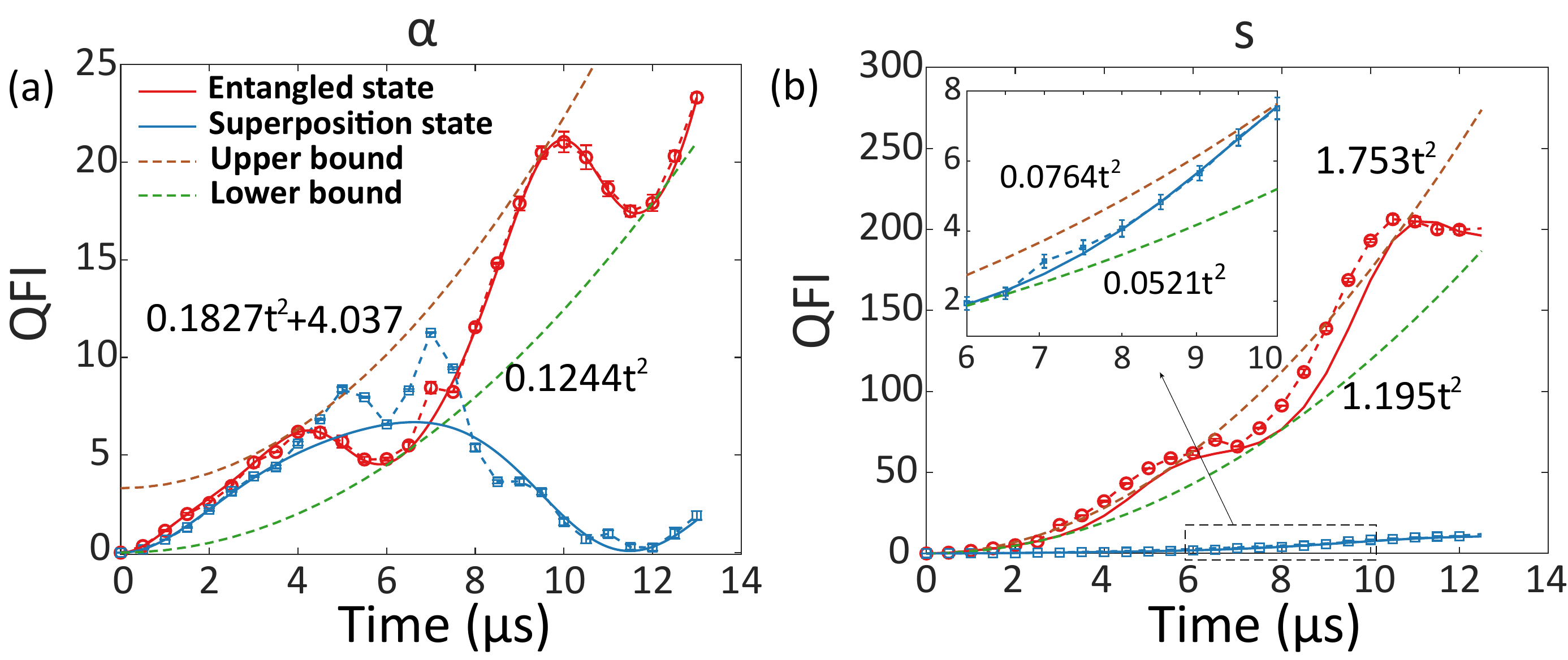}
\caption{Conditional sensing with the experimentally prepared product (blue) and Bell (red) probes. (\textbf{a}) Non-multiplicative parameter $\alpha$. (\textbf{b}) Multiplicative parameter $s$; the inset resolves the smaller product-state response. Solid curves show the model QFI; points with dashed guides show model-assisted QFI estimates inferred from population dynamics. Direct population CFI equals QFI for the ideal Bell probe but generally differs for the product probe. The quadratic curves in (\textbf{b}) bound the oscillatory QFI. The quadratic curves in (\textbf{a}) serve as guides over the displayed interval.}
\label{fig:fisher_prepared}
\end{figure}

Figures~\ref{fig:fisher_prepared}(a,b) show the conditional sensing results for $\alpha$ and $s$, respectively. The model-assisted QFI estimates follow the theoretical trend for the Bell probe. For the multiplicative parameter $s$, the generator has an overall factor of the interrogation time, so the conditional QFI is a quadratic factor multiplied by an oscillatory, state-dependent coefficient. The upper and lower envelopes in Fig.~\ref{fig:fisher_prepared}(b) describe this behavior for the two prepared probes. This overall $t^2$ factor also arises in conventional Hamiltonian estimation; the non-Hermitian evolution changes the state-dependent prefactor through normalization. For the non-multiplicative parameter $\alpha$, the generator has a more complicated time dependence, and the quadratic curves in Fig.~\ref{fig:fisher_prepared}(a) are guides over the displayed interval. The role of the non-Hermitian evolution is instead to reshape the conditional state and its time-dependent sensitivity while also changing the survival probability.

The state $\ket{+}^{\otimes2}$ is the product probe implemented in the experiment, but it is not the optimal separable benchmark. In the Hermitian limit it is an eigenstate of the generator for $s$ and therefore has vanishing sensitivity to that parameter. We consequently optimize the conditional QFI point by point over all pure product inputs. This fixed-time optimization differs from optimizing a fixed input over a time-dependent envelope. The Bell-state probe exceeds this optimized benchmark within specific interrogation-time windows for both $s$ and $\alpha$, rather than throughout the evolution~\cite{Yuan_SM}. The resulting conditional entanglement advantage is therefore genuine but time dependent.

\begin{figure}[tbp]
\centering
\includegraphics[width=\linewidth]{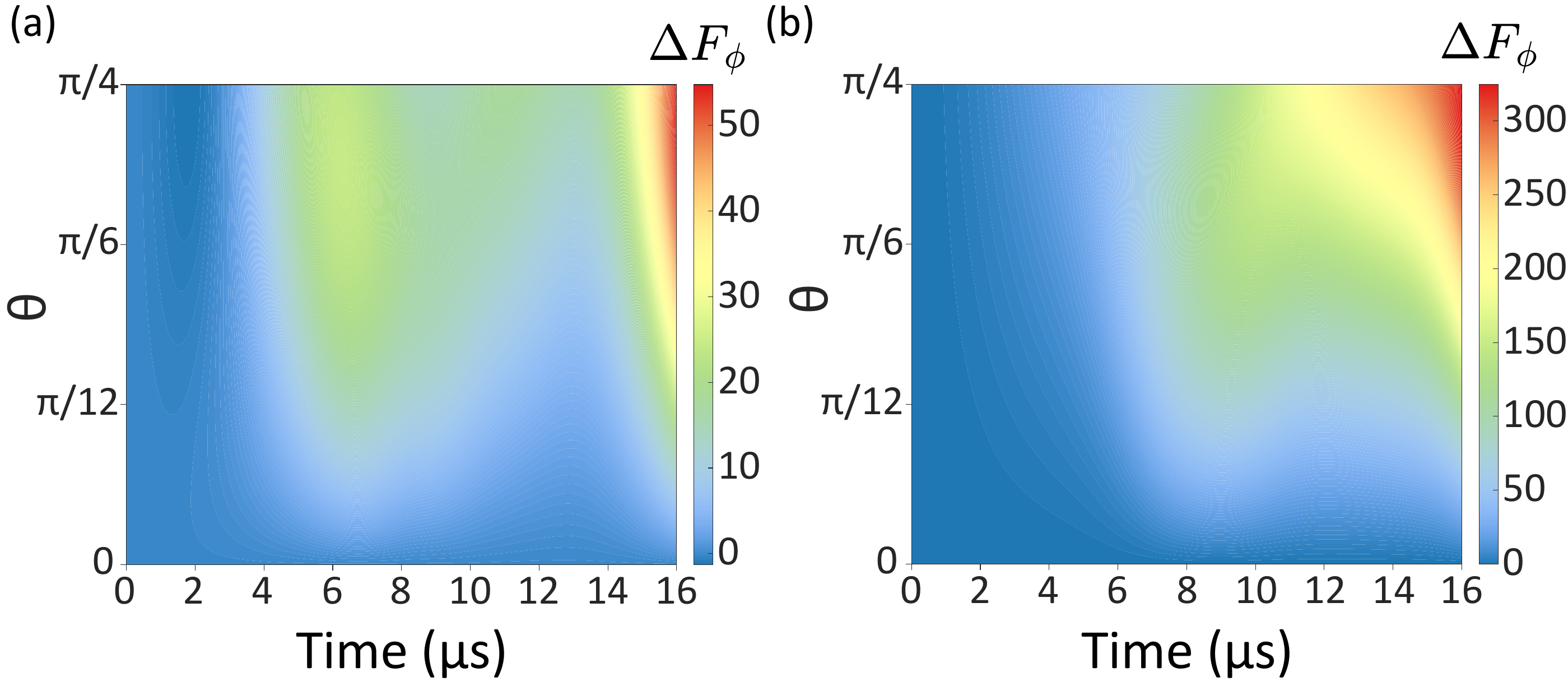}
\caption{Theoretical comparison of specified input-state families for (\textbf{a}) $\phi=\alpha$ and (\textbf{b}) $\phi=s$. The color scale gives $\Delta F_\phi=F_\phi[\varphi_e]-F_\phi[\varphi_s]$, where $\ket{\varphi_e}=\cos\theta\ket{00}+\sin\theta\ket{11}$ and $\ket{\varphi_s}=(\cos\theta\ket0+\sin\theta\ket1)^{\otimes2}$. At $\theta=\pi/4$, these reduce to the two prepared probes. These families do not replace the optimized product-state benchmark.}
\label{fig:fisher_families}
\end{figure}

Fig.~\ref{fig:fisher_families}(a,b) compare two chosen state families and illustrate how the conditional QFI depends on the input state for $\alpha$ and $s$, respectively. The entangled family $\ket{\varphi_e}=\cos\theta\ket{00}+\sin\theta\ket{11}$ evolves from a product state to the Bell state as $\theta$ increases from $0$  to $\pi/4$, whereas $\ket{\varphi_s}=(\cos\theta\ket0+\sin\theta\ket1)^{\otimes2}$ remains separable. Because the families differ in local populations and coherences as well as in entanglement, their QFI difference cannot be interpreted as the net contribution of entanglement and does not replace the optimized product benchmark. At $\theta=\pi/4$, these families reduce to the two experimentally prepared probes. 

The entangled probe can benefit from a nonzero covariance between the two local generators, while this covariance vanishes for a product state~\cite{Yuan_SM}. A positive covariance does not guarantee an advantage over the optimized product probe at every time because the local variances are also state dependent. In addition, the QFI of the normalized state quantifies sensitivity per retained event. Fig.~\ref{fig:results}(a,b) supplies the corresponding survival probability. When all initial preparations are counted, the conditional information must be weighted by this probability, and the parameter dependence of the success/failure outcome supplies additional information. Accordingly, the measurement number in the Cram\'er--Rao bound counts retained events for the conditional QFI but total initial trials for a survival-weighted analysis. The existing measurements establish the conditional comparison; a complete per-trial advantage additionally requires the parameter derivative of the survival probability and is therefore kept distinct from the experimental claim.

In summary, we have experimentally investigated the interplay between initial entanglement and conditional non-Hermitian sensing in a two-ion system. By subjecting separable and Bell-state probes to the same local  non-Hermitian   sensing dynamics, we isolate the contribution of the initial inter-qubit correlations from that of correlations generated during the sensing evolution. Within the conditional description, the Bell-state probe achieves a larger QFI than the optimized pure-product benchmark over specific interrogation-time windows for both multiplicative and non-multiplicative Hamiltonian parameters. This enhancement is associated with the nonlocal covariance between the local parameter generators, which is absent for product probes.

These results clarify the complementary roles of entanglement and non-Hermitian dynamics in quantum sensing. The non-Hermitian evolution reshapes the state and its time-dependent parameter response~\cite{yu_toward_2024}, whereas entanglement provides access to correlations that can increase the conditional sensitivity under the same local dynamics. Importantly, the observed enhancement should not be identified with the quadratic interrogation-time dependence itself: for the multiplicative parameter $s$, the QFI contains an overall $t^2$ factor that also arises in conventional Hamiltonian estimation. while for $\alpha$ the generator has a more complicated time dependence. The advantage demonstrated here is therefore a state-dependent enhancement of the conditional information, rather than a consequence of a particular time-scaling law.

An important next step is to determine how this conditional advantage translates into metrological performance when all initial preparations are counted as resources. Because  non-Hermitian sensing involves parameter-dependent survival, such an assessment must incorporate both the survival probability and the information carried by the success/failure record, in addition to the information contained in the surviving state. Extending this resource-aware framework to larger entangled probes, multiparameter estimation, and sensing protocols with tunable  non-Hermitian interactions or operating points closer to exceptional points may reveal more general regimes in which quantum correlations and non-Hermitian dynamics can be jointly exploited for precision measurement.

This work was supported by National Natural Science Foundation of China under Grant Nos. 12534020, 12574545, 12504597 and U25D9005, by the Postdoctoral Science Foundation of China under Grants No. 2024M760627 and No. 2025M773364, by Guangdong Provincial Quantum Science Strategic Initiative under Grant Nos. GDZX2305004 and GDZX2505001, by the Special Project for Research and Development in Key Areas of Guangdong Province under Grant No. 2020B0303300001, by Science and Technology Project of SGCC 52120025005C-338-WLCY, and by Nansha Senior Leading Talent Team Project under Grant No. 2021CXTD02.

\bibliography{quantum_mea}    

\end{document}


\title{Supplementary Materials for ``Entanglement-assisted conditional non-Hermitian sensing with trapped ions''}

\author{B. Wang}
\author{W.-F. Yuan}
\author{G.-Y. Ding}
\author{W.-Q. Ding}
\author{H.-J. Du}
\author{J.-C. Li}
\author{N. Li}
\author{F. Zhou}
\author{J.-Q. Zhang}
\author{T.-P. Xiong}
\author{M. Feng}

\maketitle

\section*{S1. Theoretical Framework}
\noindent\textbf{S1.1 Effective Non-Hermitian Hamiltonian and Exceptional Point}

\noindent During sensing the two ions undergo local evolution generated by $H_{\mathrm{tot}}=H_{\mathrm{eff}}\otimes\mathbb I+\mathbb I\otimes H_{\mathrm{eff}}$, with
\begin{equation}
H_{\mathrm{eff}}=s\bigl(\sigma_x-2i\sin\alpha\ket1\bra1\bigr)
=s\sigma_x-i\gamma\ket1\bra1,
\qquad s=\Omega/2,\quad\gamma=2s\sin\alpha.
\label{eq:SH}
\end{equation}
The entangling gate is completed before this sensing sequence; the Hamiltonian in Eq.~\eqref{eq:SH} contains no inter-ion interaction. It follows that $U_\phi(t)=u_\phi(t)\otimes u_\phi(t)$, where $u_\phi(t)=e^{-iH_{\mathrm{eff}}t}$ and $\phi\in\{s,\alpha\}$. Here $H_{\mathrm{eff}}$ acts on a single ion, whereas $H_{\mathrm{tot}}$ acts on both ions. Thus both ions experience the same local evolution in this model. As in the main text, $\gamma=\Gamma_{\mathrm{eff}}/2$, where $\Gamma_{\mathrm{eff}}$ is the population decay rate of an undriven $\ket1$ state. Derivatives with respect to $s$ hold $\alpha$ fixed, while derivatives with respect to $\alpha$ hold $s$ fixed.

The single-ion eigenvalues are $E_{\pm}=\frac12(-i\gamma\pm\sqrt{\Omega^2-\gamma^2})$. They degenerate at $\gamma=\Omega=2s$, which defines the exceptional point. For $\gamma<\Omega$ the system is in the exact $\mathcal{PT}$-symmetric phase with real eigenvalues and oscillatory dynamics; for $\gamma>\Omega$ it is in the broken phase with complex eigenvalues. At the experimental setting $\alpha=\pi/10$, $\gamma/\Omega=\sin\alpha\simeq0.31$, in the exact phase.

\noindent\textbf{S1.2 Conditional QFI and the parameter generator}

\noindent For a parameter-independent pure initial state $\ket{\psi_0}$, define the unnormalized surviving state $\ket{\widetilde\psi_\phi}=U_\phi\ket{\psi_0}$, its survival probability $p_\phi=\braket{\widetilde\psi_\phi}{\widetilde\psi_\phi}$, and the normalized state $\ket{\Psi_\phi}=\ket{\widetilde\psi_\phi}/\sqrt{p_\phi}$. The QFI of the surviving branch is~\cite{braunstein_statistical_1994,toth_quantum_2014}
\begin{equation}
    F_\phi=4\left(\braket{\partial_\phi\Psi_\phi}{\partial_\phi\Psi_\phi}-\left|\braket{\Psi_\phi}{\partial_\phi\Psi_\phi}\right|^2\right).
\label{eq:pureQFI}
\end{equation}
With $g_\phi=i(\partial_\phi U_\phi)U_\phi^{-1}$, this becomes~\cite{yu_quantum_2023}
\begin{equation}
    F_\phi=4\left(\langle g_\phi^\dagger g_\phi\rangle_\phi-|\langle g_\phi\rangle_\phi|^2\right),
\label{eq:F-phi}
\end{equation}
where all expectation values are evaluated in $\ket{\Psi_\phi}$.

The QFI bounds the classical Fisher information (CFI) of a specified readout. For $n_{\mathrm{succ}}$ independent surviving events, the conditional quantum Cram\'er--Rao bound is $\operatorname{Var}(\widehat\phi)\geq[n_{\mathrm{succ}}F_\phi]^{-1}$~\cite{braunstein_generalized_1996}. If the resource is instead $N$ initial preparations, the survival probability and the information in the success/failure record must also be included, as derived in Section S1.6. 

\noindent\textbf{S1.3 Population measurement and attainable information}

\noindent The experiment obtains the computational-basis populations after survival, with $q_{00}+q_{01}+q_{10}+q_{11}=1$. The information of this measurement is
\begin{equation}
    I_\phi^{\mathrm{pop}}=\sum_{m\in\{00,01,10,11\}}\frac{(\partial_\phi q_m)^2}{q_m},
\label{eq:popFI}
\end{equation}
with zero-probability outcomes treated by their continuous limit. It obeys $I_\phi^{\mathrm{pop}}\leq F_\phi$.

We evaluate $q_m$ from the normalized state in Eq.~\eqref{eq:pureQFI} and differentiate with respect to $s$ or $\alpha$. For the ideal Bell input $\ket{\psi_e}=(\ket{00}+\ket{11})/\sqrt2$, the population CFI agrees with the conditional QFI for both parameters throughout the modeled sensing interval. For the prepared product input $\ket{\psi_s}=\ket{+}^{\otimes2}$, it is generally lower. Accordingly, the points in main-text Fig.~3 are model-assisted QFI estimates inferred from population dynamics, with the assumed pure-state evolution supplying phase and parameter-response information; they are distinct from the population CFI in Eq.~\eqref{eq:popFI}. The continuous curves show the ideal model QFI.

\noindent\textbf{S1.4 Contribution of initial inter-qubit correlations}

\noindent Factorization of $U_\phi$ implies $g_\phi=g_\phi^{(1)}+g_\phi^{(2)}$. For a non-Hermitian generator, define $V_j=\langle(g_\phi^{(j)})^\dagger g_\phi^{(j)}\rangle-|\langle g_\phi^{(j)}\rangle|^2$ and $C_{12}=\langle(g_\phi^{(1)})^\dagger g_\phi^{(2)}\rangle-\langle(g_\phi^{(1)})^\dagger\rangle\langle g_\phi^{(2)}\rangle$, with expectations in the normalized two-qubit state. Expanding Eq.~\eqref{eq:F-phi} gives
\begin{equation}
    F_\phi=4\bigl[V_1+V_2+2\operatorname{Re}C_{12}\bigr].
\label{eq:covariance}
\end{equation}
For a product input the conditional state stays a product and $C_{12}=0$. Initial entanglement permits a nonzero covariance, whose sign and magnitude change with time. A positive covariance can enhance sensitivity, but does not alone prove an advantage over the optimized product-state benchmark, because the local terms $V_j$ also depend on the input.

\noindent\textbf{S1.5 Optimal pure-product benchmark}
\label{sec:S1.5}

\noindent We compare the prepared Bell probe with the best pure-product input under the same fixed local dynamics. Writing $\ket{\chi_j}=\cos(\vartheta_j/2)\ket0+e^{i\varphi_j}\sin(\vartheta_j/2)\ket1$ for $j=1,2$ includes all local pure states, with independent population angles and relative phases. The benchmark is
\begin{equation}
    F_{\phi,\mathrm{sep}}^{\mathrm{opt}}(t)=\max_{\substack{0\leq\vartheta_1,\vartheta_2\leq\pi\\0\leq\varphi_1,\varphi_2<2\pi}}F_\phi[\ket{\chi_1}\otimes\ket{\chi_2};t],\qquad\phi\in\{s,\alpha\}.
\label{eq:sep}
\end{equation}
Only the input angles vary in this optimization. The Hamiltonian, sensing parameters, interrogation time, normalization prescription, and QFI definition remain the same for the Bell and product probes. This is an optimized pure-product benchmark; no optimization over mixed separable inputs is claimed.

For the multiplicative parameter, let $H_0=\sigma_x-2i\sin\alpha\ket1\bra1$, so that $H_{\mathrm{eff}}=s H_0$ and $g_s=t(H_0\otimes\mathbb I+\mathbb I\otimes H_0)$. Because finite-time $u$ is invertible, normalized local outputs cover all pure single-qubit states as the pure input varies. For one output state, the local generator variance divided by $t^2$ is
\begin{equation}
    \frac{V_s^{(1)}}{t^2}=\operatorname{Var}(\sigma_x)+\sin^2\alpha\operatorname{Var}(\sigma_z)+2\sin\alpha\langle\sigma_y\rangle.
\label{eq:localvariance}
\end{equation}
Its maximum is $(1+\sin\alpha)^2$, attained by the $\sigma_y$ eigenstate with eigenvalue $+1$. The two independent local contributions give the exact conditional bound
\begin{equation}
    F_{s,\mathrm{sep}}^{\mathrm{opt}}(t)=8\left(1+\sin\alpha\right)^2t^2.
\label{eq:sepS}
\end{equation}
This is a bound optimized over inputs at each fixed $t$. It does not imply that one fixed prepared product state has a time-independent QFI prefactor.

For $\alpha$, the generator includes noncommuting contributions from $H_{\mathrm{eff}}$ and $\partial_\alpha H_{\mathrm{eff}}$, so the corresponding benchmark is evaluated point by point. For each trial pair $(\ket{\chi_1},\ket{\chi_2})$, compute $u_\alpha$, the normalized two-qubit output, $g_\alpha=i(\partial_\alpha U_\alpha)U_\alpha^{-1}$, and then Eq.~\eqref{eq:F-phi}; maximize that value over the four input angles in Eq.~\eqref{eq:sep}. The comparison must use the same parameter convention and time as the Bell-probe calculation. Because the product optimum and Bell response vary with time, the Bell probe need not exceed the benchmark at every interrogation time.

\begin{figure*}[t!]
		\centering
		\includegraphics[width=1.0\textwidth]{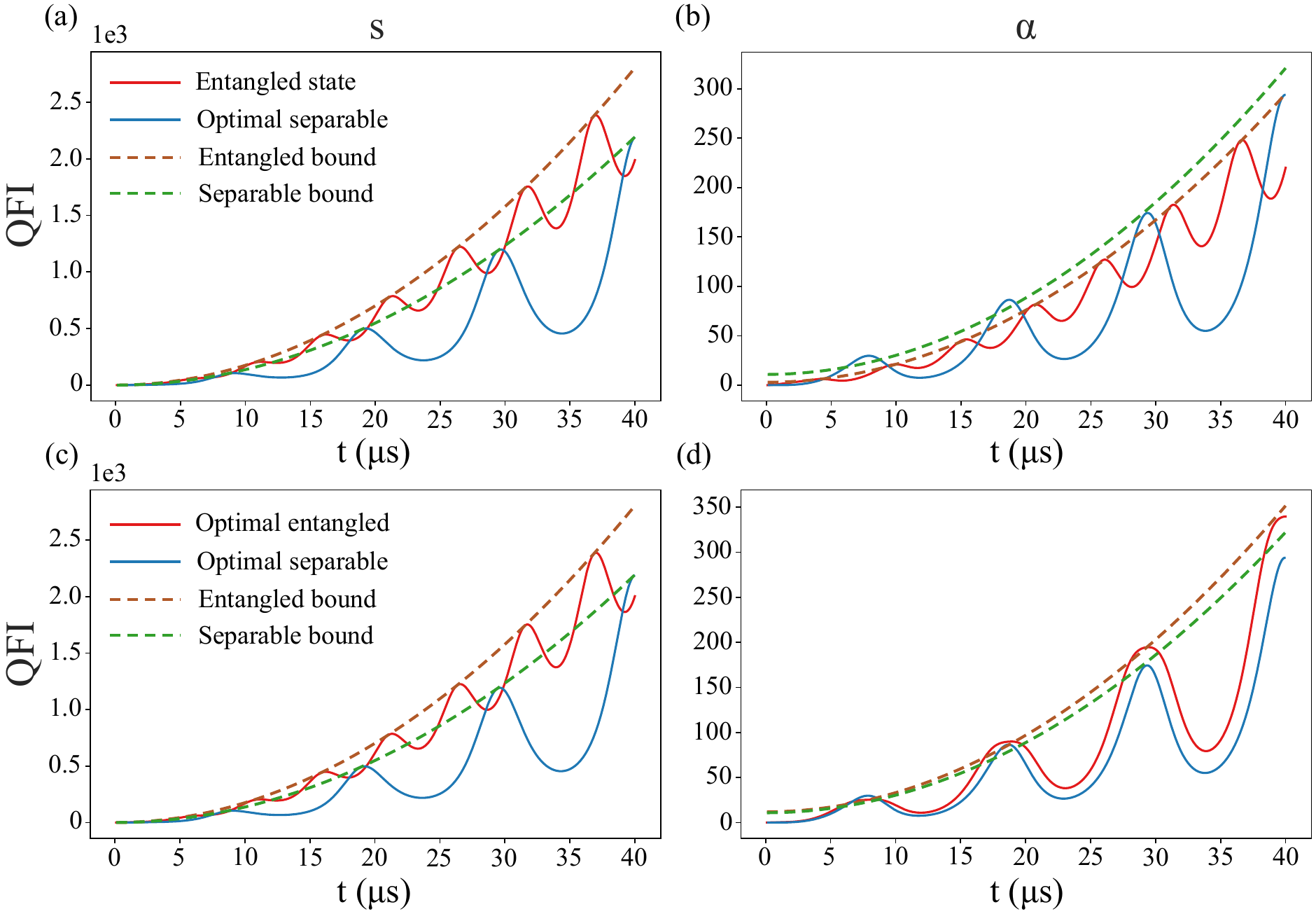}
		\caption{\textbf{Conditional sensing with the separable (blue) and entangled (red) probes.} (\textbf{a/c}) Multiplicative parameter $s$. (\textbf{b/d}) Non-multiplicative parameter $\alpha$. Solid curves show the model QFI of the fixed inputs selected for the envelope comparison; brown and green dashed lines show their upper envelopes, rather than the pointwise benchmark in Eq.~\eqref{eq:sep}. (\textbf{a/b}) Envelope-selected product input versus experimentally prepared entangled state. (\textbf{c/d}) Envelope-selected product and entangled inputs.}
		 \label{fig:optimal}
\end{figure*}

The benchmark in Eq.~\eqref{eq:sep} is optimized over all pure product initial states. The following Fig.~\ref{fig:optimal} instead compares fixed-input envelopes at $s=2\pi\times50\,\mathrm{kHz}$ and $\alpha=\pi/10$ over $0\le t\le40\,\mu\mathrm{s}$; this is distinct from the fixed-time optimization in Eq.~\eqref{eq:sep}.

For the multiplicative parameter $s$, we maximize the upper envelope $C^+=\max_t F_s(t)/t^2$ over all product inputs. The optimal fixed product state is $|\psi_{\rm sep}^\star\rangle\approx|00\rangle$ (with $|11\rangle$ giving the same upper-envelope value), giving $C_{\rm sep}^+=1.3708$. The experimentally prepared Bell probe gives $C_{\rm Bell}^+=1.7528$, so that the upper-envelope ratio is
\begin{equation}
R_s^+=\frac{C_{\rm Bell}^+}{C_{\rm sep}^+}\approx 1.279 .
\end{equation}
This ratio is below $2$, but an actual conditional precision comparison requires the QFI values at the same interrogation time and the same retained-event count, rather than the ratio of envelope coefficients.

For the non-multiplicative parameter $\alpha$, we optimize the product input for the upper envelope fitted as $c\,t^2+b$. The optimal product state is $|\psi_{\rm sep}^\star\rangle\approx(0.991|0\rangle+0.096\,i|1\rangle)^{\otimes 2}$, giving $c_{\rm sep}=0.1947$, $c_{\rm Bell}=0.1826$, so that
\begin{equation}
R_\alpha^+=\frac{c_{\rm Bell}}{c_{\rm sep}}\approx 0.942<1 .
\end{equation}
Using the lower envelope instead yields $R_\alpha^-\approx 1.00$. These fitted-envelope ratios do not exclude a conditional advantage within the specific time windows identified by the pointwise comparison in the main text.

For completeness, Fig.~\ref{fig:optimal}(c,d) also shows fixed entangled inputs selected for the envelope comparison. For the multiplicative parameter $s$, the entangled input shown is the Bell state, and the envelope ratio remains $R_s=1.279$. For the non-multiplicative parameter $\alpha$, the entangled input shown is a weakly entangled state close to $|00\rangle$, with a small $|11\rangle$ component and residual single-excitation amplitudes. It gives $c_{\rm ent}=0.2124$, $R_\alpha=c_{\rm ent}/c_{\rm sep}\approx 1.091$.

\noindent\textbf{S1.6 Postselection and information per initial preparation}\label{sec:S1.6}

\noindent Let $p_\phi(t)=\lVert U_\phi(t)\ket{\psi_0}\rVert^2$ be the survival probability. If only successful events are retained, the available information is $F_\phi$ per retained event for an optimal readout, or $I_\phi^{\mathrm{pop}}$ for the population measurement in Section S1.3. The Cram\'er--Rao bound for $n_{\mathrm{succ}}$ retained events uses this same count. For $N$ initial preparations, the successful branch contributes $Np_\phi I_\phi^{\mathrm{pop}}$ to the population-readout FI. Recording whether each trial survives gives the additional Bernoulli information, so the joint information per initial preparation is
\begin{equation}
    I_\phi^{\mathrm{trial}}=p_\phi I_\phi^{\mathrm{pop}}+\frac{(\partial_\phi p_\phi)^2}{p_\phi(1-p_\phi)}.
\label{eq:trialFI}
\end{equation}
The full bound uses $N I_\phi^{\mathrm{trial}}$. If the conditional readout is optimized, its $I_\phi^{\mathrm{pop}}$ can be replaced by $F_\phi$ as a model-level attainable upper value for that branch. No information internal to the failed branch is included in Eq.~\eqref{eq:trialFI}. The endpoints $p_\phi=0,1$ are interpreted by continuity.

In the experiment, the unnormalized total computational-subspace population $P_{\mathrm{total}}(t)$ records the survival probability at the chosen working point. Evaluating the second term in Eq.~\eqref{eq:trialFI} experimentally requires the derivative of survival with respect to the estimated parameter, which is not fixed by a single time trace at one parameter value. We therefore keep the conditional comparison of the measured probes distinct from a complete experimental claim of advantage per initial preparation. The pure-product input optimizing Eq.~\eqref{eq:sep} may also differ from the one optimizing Eq.~\eqref{eq:trialFI}, because the input affects $p_\phi$.

\section*{S2. Experimental Methods and Characterization}

\noindent\textbf{S2.1 Entanglement Generation via the Mølmer–Sørensen Gate}

\noindent A maximally entangled Bell state, $\ket{\psi_e}=(\ket{00}+\ket{11})/\sqrt2$, was prepared using a Mølmer–Sørensen (MS) gate, which is robust against thermal excitations of the motional mode. The MS gate operates by applying a bichromatic laser field to both ions, with frequencies near the first red and blue sidebands, symmetrically offset from the qubit carrier by the motional frequency plus the small sideband detuning $\xi$. The resulting Hamiltonian is:
\begin{equation}
    H_{bic}=\frac{\eta\Omega}{2}(ae^{i\xi t}+a^\dagger e^{-i\xi t})(\sigma_x^{(1)}+\sigma_x^{(2)}),
\label{eq:bic}
\end{equation}
where, $a^\dagger$ and $a$ stand for the creation and annihilation operators of the motional mode. $\sigma_x^{(j)}$ is the Pauli-X operator for the $j$-th ion. $\Omega$ is the Rabi frequency for each tone of the bichromatic field. $\eta$ is the Lamb-Dicke parameter.

\begin{figure*}[t!]
		\centering
		\includegraphics[width=0.6\textwidth]{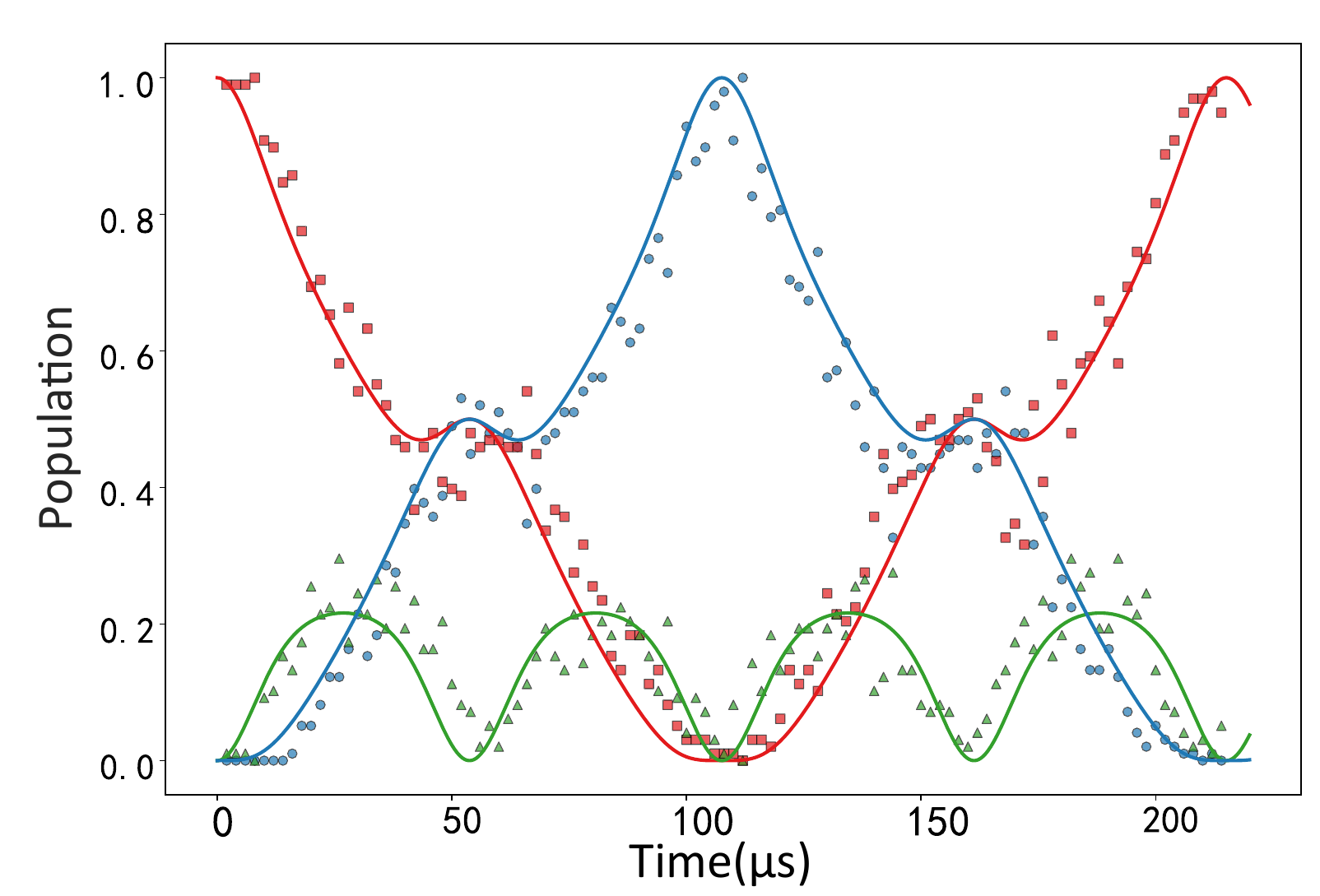}
		\caption{\textbf{Time evolution of MS gate.} The solid lines show the theoretical predictions for the time evolution of the populations of states $\ket{11}$ (blue), $\ket{00}$ (red), and the combined population $P_{01}+P_{10}$ (green). Experimental data obtained from 10,000 measurement repetitions per time point are shown as dots with corresponding colors. The data agree with the theoretical prediction within the propagated uncertainty, which validates the operation of the entangling gate. The gate duration is $T_{\text{gate}} = 53.8~\mu\text{s}$.}
		 \label{fig:entanglement_process}
\end{figure*}

The gate utilizes the breathing mode of the ion chain, with a frequency of $\omega_b=2\pi\times1.273$ MHz. The experimental parameters were carefully chosen with a Lamb-Dicke parameter of $\eta=0.06$, a Rabi frequency of $\Omega=2\pi\times155$ \text{kHz}, and a symmetric detuning of $\abs{\xi}=2\eta\Omega=2\pi\times18.6$ kHz. These parameters result in a gate time of $53.8~\mu$s. To suppress off-resonant transitions, the driving pulse was shaped with a 10 $\mu s$ Blackman window at its start and end, controlled by an arbitrary waveform generator. The population dynamics during the gate operation is shown in Fig.~\ref{fig:entanglement_process}, the data agreeing with the theoretical prediction within the propagated uncertainty.

\begin{figure*}[t!]
		\centering
		\includegraphics[width=0.6\textwidth]{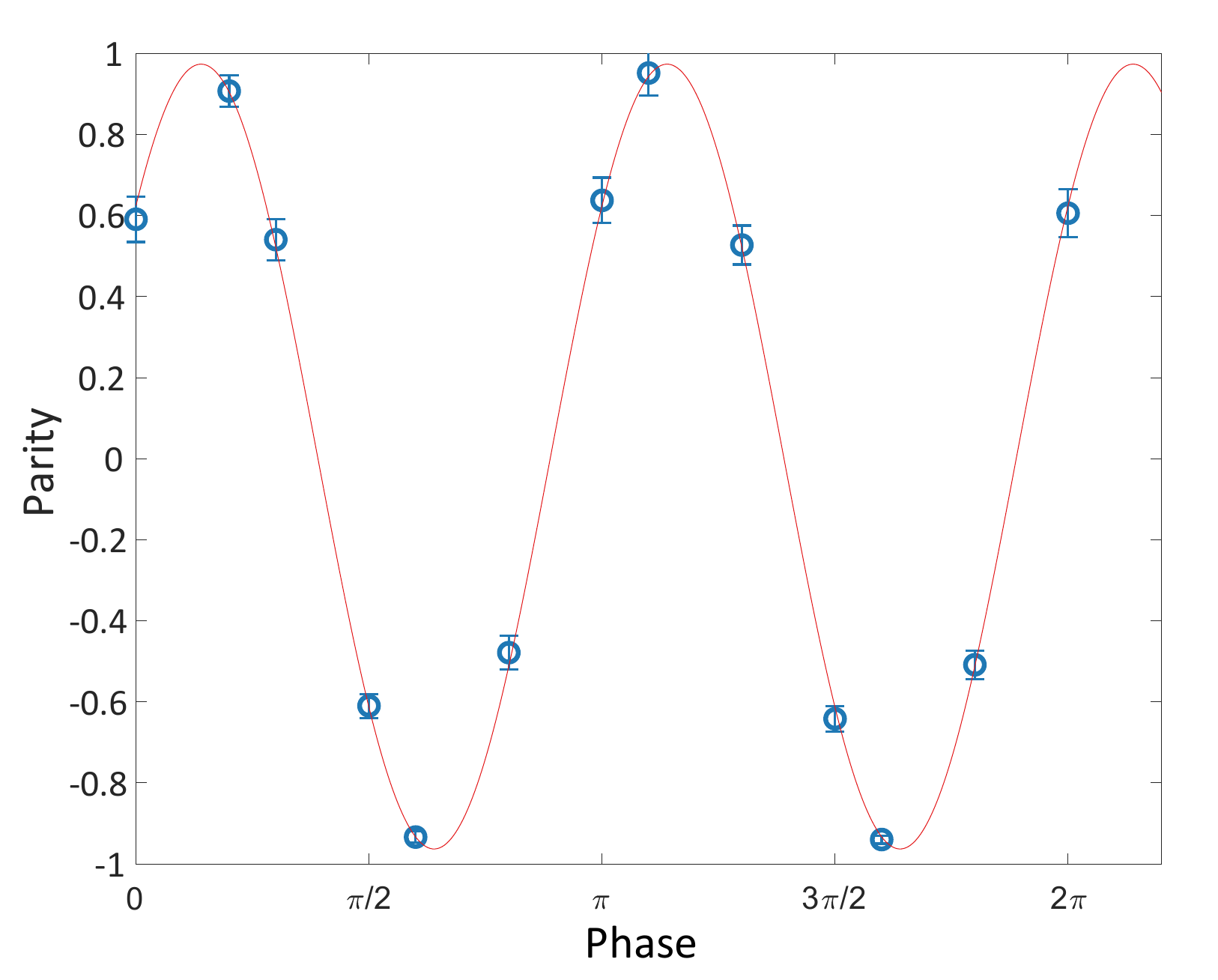}
		\caption{\textbf{Parity oscillation for Bell state fidelity measurement.} The parity signal oscillates as a function of the phase of the $\pi/2$ pulse applied after the MS gate. Experimental data (dots) are fitted with a sinusoidal function (solid line) yielding a high-contrast parity oscillation. This high contrast, combined with the measured populations, gives a Bell state fidelity of $F \approx 0.992$, confirming the high quality of the generated entanglement.}
\label{fig:entanglement}
\end{figure*}

The fidelity of the generated Bell state was quantified using parity oscillations. After applying the MS gate, a phase-varying $\pi/2$ pulse was implemented and the parity was measured. As shown in Fig.~\ref{fig:entanglement}, the fitted oscillation amplitude was $A\approx0.9861$. Combined with the measured populations $P_{00}=0.506\pm0.051$ and $P_{11}=0.492\pm0.051$ at $T_{gate}$, the Bell state fidelity was calculated to be $F=\frac{P_{00}+P_{11}+A}{2}\approx0.992$.

The primary sources of error in the MS gate arise from state preparation and measurement (SPAM) error and laser intensity drifts, as detailed in Section S2.2. The most significant off-resonant effect, a residual common-mode laser detuning, is already quantified in the error budget (0.04~\%). Other, more subtle off-resonant contributions are not separately tabulated as their aggregate impact is negligible for this experiment. The corrected Bell-state preparation fidelity is $0.996(1)$. This high fidelity confirms the high quality of the entangled state, providing a robust foundation for the subsequent metrology experiments.

\noindent\textbf{S2.2 Error Budget and Analysis}\par\nobreak

\noindent The precision of model-assisted QFI estimates inferred from the experiment is limited by preparation and measurement imperfections, summarized in the error budget below. The estimation precision in our experiment is subject to several independent sources of error. Their propagation must therefore follow the same model-assisted reconstruction. We present a detailed budget of the systematic errors in our experiment, which is similar to the error sources in~\cite{yuan_beating_2026} but different in the total amount. The primary errors, their estimated magnitudes and determination methods are summarized in Table.~\ref{tab:error}.

The dominant error in our system arises from the SPAM error. This includes imperfections in initializing the quantum state as well as infidelities in the projective measurement process. To characterize this, we employ a model that treats the readout of each ion as an independent process with characteristic error rates. The probability of misidentifying a bright ion (in $\ket{0}$) as dark is denoted by $\epsilon_\downarrow$, while the probability of misidentifying a dark ion (in $\ket{1}$) as bright is denoted by $\epsilon_\uparrow$. These rates are determined by preparing the two-ion system in the $\ket{00}$ and $\ket{11}$ states, respectively, and then measuring the population in the subspace corresponding to a single bright ion ${P_{01}+P_{10}}$. Under the independent, identical readout-error model, these single-bright populations are $2\epsilon_\downarrow(1-\epsilon_\downarrow)$ and $2\epsilon_\uparrow(1-\epsilon_\uparrow)$, respectively. The small-error solution determines each rate; the rates also include any preparation error not removed by calibration. The total SPAM error per ion is then taken as the average of these two rates, resulting in a value of 0.498~\%.

The second most significant contribution to our error budget stems from slow drifts in the intensity of the 729 nm laser, which directly governs the Rabi frequency $\Omega$. These drifts, occurring over timescales of hours, lead to a miscalibration of the coherent drive strength $s=\Omega/2$. At fixed engineered loss rate, a drift of $s$ also changes the inferred ratio $\gamma/(2s)=\sin\alpha$ and hence the inferred parameter $\alpha$. We actively stabilize the laser system and frequently recalibrate the Rabi frequency; however, a residual drift persists. This error is quantified through long-term statistical monitoring of the Rabi frequency, from which we assign a contribution of 0.2~\% to the total uncertainty.

A significant error source in our non-Hermitian operation arises from photon scattering during the engineered dissipation process. The 854 nm laser, which couples the $\ket{1}$ state to the short-lived $\ket{p}$ state for implementing controlled dissipation, introduces decoherence through scattering events. We calculate the photon scattering rate using the measured decay rate $\Gamma_{\text{eff}}$, laser parameters, and the natural linewidth $\Gamma_{|P\rangle}\approx2\pi\times23~\text{MHz}$ of the $\ket{p}$ state. For our experimental parameters ($\alpha=\pi/10$, $s=2\pi\times50~\text{kHz}$), we estimate the photon scattering error to be 0.156~\% for the typical evolution times used in our experiments.

The error labeled "Residual Laser Detuning" specifically refers to a residual common-mode detuning of the bichromatic laser fields used in the MS gate from their respective red and blue motional sidebands. This detuning disrupts the closure of the phase space trajectory, leading to a reduction in gate fidelity. The magnitude of this error, 0.04~\%, was inferred from the measured fidelity of the Bell state and its known sensitivity to laser detuning. By comparing the achieved fidelity with the theoretically predicted maximum fidelity, we determined the effective residual detuning and calculated the corresponding state population error from a numerical model.

Errors associated with the motional state of the ion chain contribute in two distinct ways. First, the residual thermal occupation of the collective motional modes, particularly the breathing mode used for the MS gate, introduces an initial imperfection. With a measured average phonon number of $\bar{n} = 0.06$ after sideband cooling, this finite temperature limits the maximum achievable gate fidelity and contributes an error of 0.0004~\%. Second, heating in motional mode during the experiment further degrades the performance. Energy is coupled into the motion of ions from the external environment over the course of the experimental sequence. Based on the independently measured heating rate of our trap (8 phonons/s), the resulting infidelity is estimated to be 0.005~\%.

Dephasing noise is typically a critical limitation as it directly erodes the phase coherence essential for sensitive quantum metrology measurements. In our experiment, this noise originates from residual low-frequency magnetic field noise and the finite linewidth of the 729 nm laser. However, its impact is exceptionally small in our setup for two key reasons. First, the primary magnetic bias field is provided by a highly stable samarium-cobalt permanent magnet, which is inherently less noisy than current-driven electromagnets. Second, and most importantly, the evolution time of our sensing protocol (up to $t=14~\mu\text{s}$) is much shorter than the ensemble dephasing time measured at $T_2^* = 4\text{ ms}$ under these stable conditions. The probability of error for a pure dephasing process is given by $\left(1 - e^{-(t/T_2^*)^2}\right) / 2$. For our maximum evolution time, this is calculated as a negligible value, confirming that dephasing is not a limiting factor in the present work.

\begin{table}
    \centering
    \begin{tabular}{ccc}
    \toprule
    \toprule
    \textbf{Error Source} & \textbf{Error ( \% )} & \textbf{Method of Estimation} \\
    \midrule
    SPAM & 0.498& Measured from state preparation and readout \\
    Laser intensity drifts & 0.2 & Measured from long-term Rabi frequency drift\\
    Non-Hermitian Operation Error & 0.156 & Calculated from scattering model\\
    Residual Laser Detuning & 0.04& Residual detuning from the energy level\\
    Heating Error & 0.005& Estimated from the heating rate in motional state\\
    Thermal Error & 0.0004 & Occupation in $n\neq0$ motional states\\
    Dephasing Noise & 0.0006 & Residual magnetic noise and laser bandwidth\\
    \midrule
    \textbf{Total} & \textbf{$\sim$0.9} & \\
    \bottomrule
    \bottomrule
    \end{tabular}
    \caption{Error budget for the non-Hermitian quantum sensing experiment. Error values are based on experimental measurements and theoretical calculations.}
    \label{tab:error}
\end{table}

It is important to note that in our experiment all the errors listed in Table.~\ref{tab:error} eventually manifest themselves as inaccuracies in the measurement of the population. The listed contributions sum to approximately 0.9~\%, which is retained as the reported aggregate population-error budget. To assess uncertainty in the model-assisted QFI, population and calibration uncertainties must be propagated through the same reconstruction model. Propagation through Eq.~\eqref{eq:popFI} instead describes uncertainty in the population CFI, which equals QFI only for an optimal readout. 

\noindent\textbf{S2.3 Local sensing implementation and scope of validation}\label{sec:S2.3}

The same 729~nm coherent-drive sequence and 854~nm dissipation scheme are applied to both ions during sensing, with no intended inter-ion gate in this interval. This supplies the experimental basis for the identical-local-channel model of Section S1.1. The measured two-ion populations are compared with the predictions of that model. The Bell-state fidelity instead characterizes the preparation of the entangled input. These observations support use of the common-parameter description within the measured precision, but do not constitute an independent site-resolved certification that the local sensing channels are exactly identical.

\section*{S3. Supplementary Theoretical Expressions and Explicit Forms}

This section provides explicit mathematical expressions and analytical results that underpin the theoretical analysis presented in the main text and Section S1. The contents here are referenced in the preceding sections for completeness and for readers interested in the detailed calculations.

\noindent\textbf{S3.1 Explicit Forms of Evolution Operator and Generators}
\label{sec:S3.1}

\noindent This subsection provides explicit mathematical forms of the evolution operator and generators used in our theoretical analysis.

In the two-qubit computational basis $\{\ket{00},\ket{01},\ket{10},\ket{11}\}$, the matrix representation of $U(t)$ is given by:
\begin{equation}
U =
\begin{pmatrix}
U_1 & U_4 & U_4 & U_5 \\
U_4 & U_2 & U_5 & U_6 \\
U_4 & U_5 & U_2 & U_6 \\
U_5 & U_6 & U_6 & U_3
\end{pmatrix},
\end{equation}
where the coefficients inside the matrix are defined as follows:
\begin{align}
U_1 &= \cos^2(\alpha - st \cos \alpha) \sec^2 \alpha,\nonumber \\
U_2 &= \frac{1}{2}[\cos(2\alpha) + \cos(2st \cos \alpha)] \sec^2 \alpha, \nonumber\\
U_3 &= \cos^2(\alpha + st \cos \alpha) \sec^2 \alpha, \nonumber\\
U_4 &= -i \cos(\alpha - st \cos \alpha) \sec^2 \alpha \sin(st \cos \alpha), \nonumber\\
U_5 &= -\sec^2 \alpha \sin^2(st \cos \alpha), \nonumber\\
U_6 &= -i \cos(\alpha + st \cos \alpha) \sec^2 \alpha \sin(st \cos \alpha).\nonumber
\end{align}

The generator $\hat{g}_{\phi} = i (\partial U_{\phi} / \partial \phi) U_{\phi}^{-1}$ for the multiplicative parameter $s$ has the matrix form:
\begin{equation}
\hat{g}_s = \begin{pmatrix}
2it \sin \alpha & t & t & 0 \\
t & 0 & 0 & t \\
t & 0 & 0 & t \\
0 & t & t & -2it \sin \alpha
\end{pmatrix}.
\label{eq:S19}
\end{equation}
For the non-multiplicative parameter $\alpha$, the generator takes the form:
\begin{equation}
\hat{g}_{\alpha} = \begin{pmatrix}
M_{1} & M_{2} & M_{2} & 0 \\
M_{3} & 0 & 0 & M_{2} \\
M_{3} & 0 & 0 & M_{2} \\
0 & M_{3} & M_{3} & -M_{1}
\end{pmatrix},
\label{eq:S20}
\end{equation}
with the matrix elements defined as:
\begin{align}
M_1 &= i\sec\alpha\left(-2st\sin^{2}\alpha + \sec\alpha\sin(2st\cos\alpha)\right), \nonumber\\
M_2 &= \frac{1}{2}\sec\alpha\left(-1 + \cos(\alpha-2st\cos\alpha)\sec\alpha - 2st\sin\alpha\right), \nonumber\\
M_3 &= -\frac{1}{2}\sec\alpha\left(-1 + \cos(\alpha+2st\cos\alpha)\sec\alpha + 2st\sin\alpha\right).\nonumber
\end{align}
These explicit forms enable the direct computation of the QFI through the relation $F_{\phi} = 4\mathrm{Var}(\hat{g}_{\phi})$.

\noindent\textbf{S3.2 Analytical Expressions for QFI}
\label{sec:S3.2}

\noindent The QFI is calculated using the general formula $F_{\phi} = 4\mathrm{Var}(\hat{g}_{\phi})$ evaluated in the normalized conditional outputs of the specified input states, using the generators provided in Section S3.1. For the separable superposition state $|\psi_{0}\rangle = (|00\rangle + |01\rangle + |10\rangle + |11\rangle)/2$, the QFI for the multiplicative parameter $s$ is:
\begin{equation}
F_{\text{sp}-s} = \frac{8t^{2}\cos^{4}\alpha\sin^{2}\alpha}{\left(-1 + \cos\left(2st \cos\alpha\right)\sin^{2}\alpha\right)^{2}}.
\label{eq:S27}
\end{equation}

The QFI for the non-multiplicative parameter $\alpha$ is:
\begin{equation}
F_{\text{sp-}\alpha} = \frac{4(m + n + o)}{\left(4 - 4\cos(2st\cos\alpha)\sin^{2}\alpha\right)^{2}},
\label{eq:S28}
\end{equation}
where
\begin{align}
m &= -2\left(-5 - s^{2}t^{2} + 4\cos(2st\cos\alpha) + \cos(4st\cos\alpha)\right), \nonumber \\
n &= \cos 2\alpha\left(6 - s^{2}t^{2} - 8\cos(2st\cos\alpha) + 2\cos(4st\cos\alpha)\right), \nonumber \\
o &= st\left[st(-2\cos(4\alpha) + \cos(6\alpha)) - 32\sin^{2}\alpha\cos\alpha\sin(2st\cos\alpha)\right]. \nonumber
\end{align}

For the maximally entangled state $|\psi_{0}\rangle = (|00\rangle + |11\rangle)/\sqrt{2}$, the QFI for the multiplicative parameter $s$ is:
\begin{equation}
F_{\text{en}-s} = \frac{8t^{2}\cos^{4}\alpha\left(3 - \cos(2\alpha)\right)}{\left(-1 + \cos\left(4st \cos\alpha\right)\sin^{2}\alpha\right)^{2}}.
\label{eq:S29}
\end{equation}
The QFI for the non-multiplicative parameter $\alpha$ is:
\begin{equation}
F_{\text{en-}\alpha} = \frac{2(d + f + g + 3)}{D^{2}},
\label{eq:S30}
\end{equation}
where
\begin{align}
D &= \cos^{2}\left(\alpha + 2st\cos\alpha\right) + \cos^{2}\left(\alpha - 2st\cos\alpha\right) + 2\sin^{2}\left(2st\cos\alpha\right), \nonumber \\
d &= \cos(2\alpha)\left(-s^{2}t^{2} - 2\cos(4st\cos\alpha) + \cos(8st\cos\alpha) + 1\right), \nonumber \\
f &= 6s^{2}t^{2} - 2\cos(4st\cos\alpha) - \cos(8st\cos\alpha), \nonumber \\
g &= st\left[st(\cos(6\alpha) - 6\cos(4\alpha)) - 32\sin^{2}(\alpha)\cos(\alpha)\sin(4st\cos\alpha)\right]. \nonumber
\end{align}

Equations~\eqref{eq:S27}--\eqref{eq:S30} contain a $t^2$ factor with an oscillatory coefficient for $s$. As in the main text, a conditional advantage is assessed at a fixed time against the optimized pure-product benchmark, independently of a fitted time envelope.

\bibliography{quantum_mea}